\documentclass[twocolumn]{aastex631}

\usepackage{amsmath,amssymb}
\usepackage{graphicx}
\usepackage{needspace}

\newcommand{\kms}{\mbox{km\,s$^{-1}$}}
\newcommand{\vlsr}{V_{\rm LSR}}
\newcommand{\vsys}{V_{\rm sys}}
\newcommand{\msun}{M_\odot}
\newcommand{\target}{1E\,1740.7$-$2942}

\journalinfo{Accepted for publication in The Astrophysical Journal Letters\quad
  \href{https://doi.org/10.3847/2041-8213/aecb3b}{\textnormal{doi: 10.3847/2041-8213/aecb3b}}}
\received{2026 October 2}
\revised{2026 November 24}
\accepted{2026 December 3}

\shorttitle{Molecular Outflow from 1E 1740.7$-$2942}
\shortauthors{Takekawa \& Oka}

\begin{document}
\hypersetup{pdftitle={A Jet-driven Bipolar Molecular Outflow from the Microquasar 1E 1740.7-2942},
  pdfauthor={Shunya Takekawa and Tomoharu Oka}}

\title{A Jet-driven Bipolar Molecular Outflow from the Microquasar 1E 1740.7$-$2942}

\correspondingauthor{Shunya Takekawa}
\email{shunya@kanagawa-u.ac.jp}

\author[0000-0001-8147-6817]{Shunya Takekawa}
\affiliation{Department of Applied Physics, Faculty of Engineering, Kanagawa University,
3-27-1 Rokkakubashi, Kanagawa-ku, Yokohama, Kanagawa 221-8686, Japan}

\author[0000-0002-5566-0634]{Tomoharu Oka}
\affiliation{Department of Physics, Institute of Science and Technology, Keio University,
3-14-1 Hiyoshi, Kohoku-ku, Yokohama, Kanagawa 223-8522, Japan}
\affiliation{School of Fundamental Science and Technology, Graduate School of Science and Technology, Keio University,
3-14-1 Hiyoshi, Kohoku-ku, Yokohama, Kanagawa 223-8522, Japan}

\begin{abstract}
We report the discovery of a bipolar molecular outflow associated with the microquasar 1E\,1740.7$-$2942.
Nobeyama 45~m observations reveal a nearly symmetric, two-sided cone of CS emission in the Central Molecular Zone.
The cone has a projected length of 9 pc and contains $\sim10^{3}\,M_\odot$ of molecular gas.
It is centered on the radio/X-ray core and aligned with the radio jets.
The northern and southern lobes are blue- and redshifted, respectively, about a systemic velocity of $\sim-65$~km\,s$^{-1}$.
Combining these observations with ALMA archival data, we probe the internal structure and kinematics at 0.12 pc resolution.
A transverse velocity gradient in the northern cone may record a long-term change in jet direction.
Compact SiO clumps on the outflow axis show exceptionally broad velocity widths, the widest spanning 50 km\,s$^{-1}$.
In the southern lobe, we detect expansion with a velocity of $\sim$20 km\,s$^{-1}$.
These results provide the first compelling evidence that a relativistic jet from a stellar-mass black hole drives a bipolar molecular outflow.
$^{13}$CO is brighter in the northern lobe and the shock tracer SiO in the southern lobe, suggesting that the jets dissipate energy closer to the core in the denser north than in the south.
Treating the molecular lobes as calorimeters, we estimate a time-averaged jet power of a few times $10^{36}$ erg s$^{-1}$.
This parsec-scale analogue of jet-driven molecular outflows in active galactic nuclei is a benchmark for how black hole jets transfer energy and momentum to molecular gas and alter its chemistry.
\end{abstract}


\section{Introduction} \label{sec:intro}
Microquasars are accreting X-ray binaries with relativistic jets \citep{Mirabel1992}.
They provide nearby laboratories for studying accretion--ejection processes in active galactic nuclei (AGN) \citep[e.g.,][]{MirabelRodriguez1999}.
Through repeated activity, their jets transfer energy, momentum, and nonthermal particles into the interstellar medium (ISM) \citep[e.g.,][]{Gallo2005}.
Recent detections of $\gamma$-rays above 0.1 PeV have also established several microquasars as Galactic PeVatrons \citep{HAWC2024,LHAASO2025}, where hadronic $\gamma$-ray emission requires dense ambient gas \citep{Tsuji2025,HESS2026}.
Despite such broad impacts, how their jets interact with cold, dense molecular gas remains poorly constrained.

Molecular-line observations have reported several structures possibly associated with microquasar jets.
The jets of GRS~1915+105 have possibly carved a molecular cavity and driven a radio bow shock on one side \citep{Tetarenko2018,Motta2025}.
Along the SS~433/W50 jets, CO clouds may trace local jet--cloud interaction \citep[e.g.,][]{Yamamoto2022,Sakemi2026}.
Linear CO filaments toward the TeV source HESS~J1023$-$575 near Westerlund~2 \citep{Fukui2026} and a one-sided CO feature at the $\gamma$-ray binary LMC~P3 \citep{Fukui2026b} may have been shaped by microquasar jets, although neither source is established as a microquasar.
Jet-driven cavities have also been proposed near GRS~1758$-$258 and MAXI~J1348$-$630 \citep{Tetarenko2020,BoschCabot2026}.
In contrast, the ionized nebulae of Cyg~X-1 and Cir~X-1 have no molecular counterparts \citep{Gallo2005,Tudose2006,DiazTrigo2021}.
Although the reported structures are suggestive, the interaction between microquasar jets and molecular gas still lacks convincing evidence.

\target, the ``Great Annihilator,'' is one of the brightest persistent hard X-ray sources toward the Galactic center and the first object called a microquasar \citep{Mirabel1992}, likely hosting a $\sim5\,\msun$ black hole \citep{Stecchini2020} with $L_{\rm bol}\sim10^{37}$ erg s$^{-1}$ \citep{Bhuvana2023}.
Its two-sided relativistic radio jets ($v_{\rm jet}\gtrsim0.75c$) have been traced to parsec-scale lobes \citep{Mirabel1992,LuqueEscamilla2015}.
Molecular gas toward \target\ has been studied for more than three decades.
\citet{BallyLeventhal1991} found a molecular cloud at $\vlsr\simeq-140$ \kms\ toward the source and proposed that the black hole accretes directly from it.
\citet{PhillipsLazio1995} imaged HCO$^{+}$ in the same cloud and found its emission offset from the radio jets, which they interpreted as a sign of enhanced ionization near the source.
\citet{HodgesKluck2009} resolved the cloud into dense parsec-scale clumps and noted that the binary may not be physically associated with it.
More recently, \citet{Tetarenko2020} reported arc-like molecular emission around the radio lobes at $\vlsr\simeq20$ \kms\ with ALMA and interpreted it as a possible jet-blown cavity.
These features appear at different velocities, and their physical connection to the jets, and even the distance to the binary, have remained unclear.

Here we report the discovery of a bipolar molecular outflow centered on \target\ with the Nobeyama Radio Observatory (NRO) 45~m telescope.
The outflow extends over a projected $\sim$9 pc and lies at velocities distinct from all previously reported features.
Combining the single-dish maps with ALMA archival data, we resolve its internal structure and kinematics at an angular resolution of $3''$.
We show that it most likely lies in the Central Molecular Zone (CMZ; Section~\ref{sec:assoc}) and adopt a distance of $D=8.3$ kpc \citep{GRAVITY2022}, at which $3''$ corresponds to 0.12 pc.

\needspace{8\baselineskip}
\section{Observations and Data Reduction} \label{sec:obs}
\subsection{Nobeyama 45~m Observations}
We mapped a $6'\times6'$ field centered at $(l,b)=(-0.884^\circ,-0.106^\circ)$ with the NRO 45~m telescope on 2024 January 26--29 and February 1.
The total telescope time was $\sim$25 hr.
We used the FOREST receiver \citep{Minamidani2016} and the SAM45 spectrometer \citep{Kamazaki2012} in on-the-fly mode.
The observed lines are CS \mbox{$J$=2--1} (97.981 GHz), SiO \mbox{$J$=2--1} (86.847 GHz), and $^{12}$CO, $^{13}$CO, and C$^{18}$O \mbox{$J$=1--0} (115.271, 110.201, and 109.782 GHz).
We checked the pointing every $\sim$80 minutes using the SiO maser VX~Sgr at 43 GHz with the H40 receiver, keeping the pointing accuracy typically better than $3''$.

We reduced the data with the Nobeyama OTF Software Tools for Analysis and Reduction (NOSTAR) package provided by NRO \citep{Sawada2008}.
After baseline subtraction, we gridded the X- and Y-scan maps onto $7\farcs5\times7\farcs5\times1$ \kms\ cubes and combined them using the basket-weave method.
The effective angular resolutions are $\sim20''$ for CS, $\sim21''$ for SiO, and $\sim19''$ for $^{12}$CO, $^{13}$CO, and C$^{18}$O.
We converted the chopper-wheel calibrated $T_{\rm A}^{*}$ to $T_{\rm mb}$ using main-beam efficiencies of 0.45 for CS, 0.50 for SiO, 0.36 for $^{12}$CO, and 0.39 for $^{13}$CO and C$^{18}$O.
The resultant rms noise levels in $T_{\rm mb}$ per 1 \kms\ channel are 0.10 K for CS, 0.06 K for SiO, 0.20 K for $^{13}$CO, 0.21 K for C$^{18}$O, and 1.3 K for $^{12}$CO.

\subsection{ALMA Archival Data and Feathering}
We reimaged the ALMA archival data of projects 2017.1.00928.S (7~m array) and 2019.1.01266.S (12~m array; PI: A.~J. Tetarenko), presented by \citet{Tetarenko2020}, in CS, SiO, and $^{13}$CO.
The interferometric images were created from the 12 and 7~m visibilities with the \texttt{tclean} task in CASA 6.6.3-22 \citep{CASA2022}, using the mosaic gridder, Briggs weighting with a robust parameter of 0.5 and the \texttt{briggsbwtaper} option, and the automatic masking procedure.
The cubes have 1 \kms\ channels and $0\farcs5$ pixels, with synthesized beams of $3\farcs1\times2\farcs6$ for CS, $3\farcs5\times2\farcs9$ for SiO, and $3\farcs6\times2\farcs6$ for $^{13}$CO.

To recover the extended emission resolved out by the interferometer, we combined the 12~m$+$7~m interferometric cubes with the Nobeyama cubes as the total-power input by using the CASA \texttt{feather} task.
We confirmed that the feathered cubes recover the Nobeyama single-dish flux and preserve the compact structures seen in the ALMA-only images.

\begin{figure*}[t]
\centering
\includegraphics[width=\textwidth]{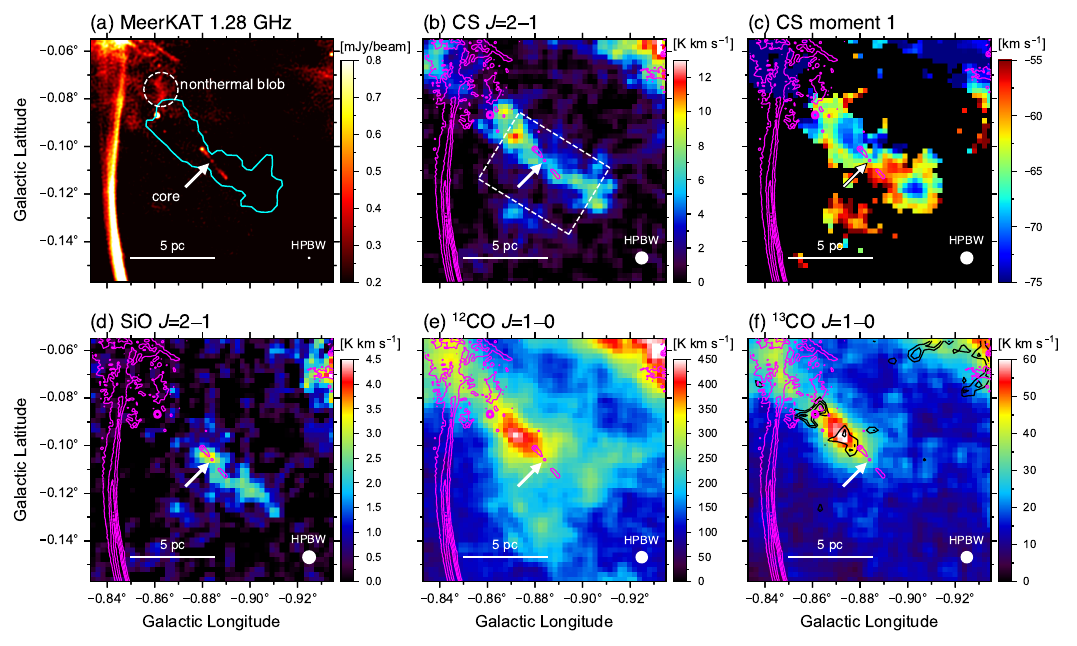}
\caption{(a) MeerKAT 1.28~GHz continuum image at $4''$ resolution \citep{Heywood2022}.
The cyan contour outlines the outflow at 3 K km s$^{-1}$ in (b).
The dashed circle marks the nonthermal radio blob.
(b) Integrated-intensity map of the CS \mbox{$J$=2--1} line over $\vlsr=-90$ to $-50$ \kms, obtained with the NRO 45~m telescope.
The dashed box indicates the field of Figure~\ref{fig:feather}.
(c) Intensity-weighted mean velocity (moment 1) map of the CS line, masked where the integrated intensity is below $3\sigma$.
(d)--(f) Integrated-intensity maps of the SiO \mbox{$J$=2--1}, $^{12}$CO \mbox{$J$=1--0}, and $^{13}$CO \mbox{$J$=1--0} lines, respectively, over the same velocity range.
The black contours in (f) show the C$^{18}$O \mbox{$J$=1--0} integrated intensity at $3\sigma$, $4\sigma$, and $5\sigma$ ($1\sigma=1.4$ K km s$^{-1}$).
The magenta contours in (b)--(f) show the MeerKAT continuum at 0.3, 0.6, 0.9, and 1.2 mJy beam$^{-1}$.
The arrows mark the radio/X-ray core.
The white filled circles in the lower-right corner of each panel indicate the half-power beam widths (HPBWs), and the scale bars correspond to 5 pc at $D=8.3$ kpc.
\label{fig:cs_overview}}
\end{figure*}

\needspace{8\baselineskip}
\section{Results} \label{sec:res}
\subsection{A Bipolar Molecular Outflow} \label{sec:bipolar}
Figure~\ref{fig:cs_overview} shows the MeerKAT 1.28~GHz continuum image toward \target\ \citep{Heywood2022} and our molecular-line maps obtained with the NRO 45~m telescope.
The continuum image (Figure~\ref{fig:cs_overview}(a)) resolves the core and the two-sided relativistic jets, which extend over $\sim2.4$ pc in total.
The CS \mbox{$J$=2--1} emission at $\vlsr=-90$ to $-50$ \kms\ reveals a molecular counterpart along the jets, a two-sided cone that extends nearly symmetrically from the radio/X-ray core (Figure~\ref{fig:cs_overview}(b)).
Its axis lies within $20^\circ$ of the jet axis, and its projected length of $\sim9$ pc is about 4 times that of the radio jets.
Just beyond the northern tip of the cone, a faint radio blob lies on the extension of the jet axis.
Its in-band spectral index over the MeerKAT L band (0.86--1.71 GHz) is $\alpha\simeq-0.9\pm0.3$ for $S_\nu\propto\nu^\alpha$ \citep{Heywood2022}, indicating nonthermal emission.
The radio blob may be a diffuse hot spot at the termination of the northern jet.

In the CS velocity field (Figure~\ref{fig:cs_overview}(c)), the northern and southern lobes are blue- and redshifted, respectively, about the mean velocity of the whole cone ($\vsys\simeq-65$ \kms).
The two-sided cone and the velocity reversal across the core are the signatures of a bipolar outflow.
A compact blueshifted feature at $\vlsr\simeq-75$ \kms\ also appears in the southern lobe, suggesting expanding motion there (Section~\ref{sec:shock}).

\begin{figure}[t]
\centering
\includegraphics[width=\columnwidth]{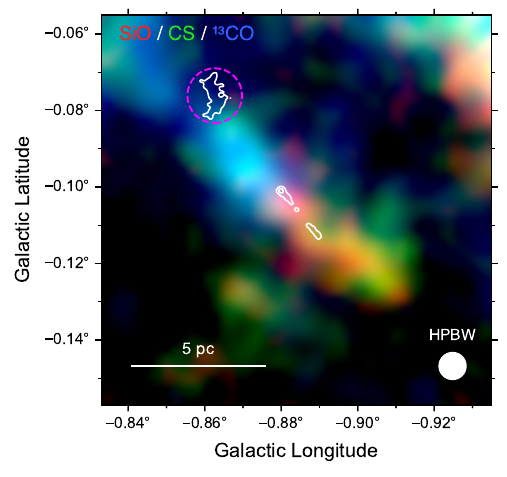}
\caption{Three-color composite map of the outflow.
Red, green, and blue represent the integrated intensities of the SiO \mbox{$J$=2--1}, CS \mbox{$J$=2--1}, and $^{13}$CO \mbox{$J$=1--0} lines in Figure~\ref{fig:cs_overview}, respectively.
Each map is smoothed with a Gaussian of $\sigma=7\farcs5$ to an effective HPBW of $\sim27''$.
The color scales span 0.4--2.5 K km s$^{-1}$ (SiO), 0.6--10 K km s$^{-1}$ (CS), and 12--50 K km s$^{-1}$ ($^{13}$CO).
The white contours show the MeerKAT continuum of the core, the jet lobes, and the radio blob (magenta dashed circle) at the levels of Figure~\ref{fig:cs_overview}.
The white filled circle in the lower-right corner indicates the HPBW of the smoothed maps, and the scale bar corresponds to 5 pc.
\label{fig:composite}}
\end{figure}

Figures~\ref{fig:cs_overview}(d)--(f) show the SiO \mbox{$J$=2--1}, $^{12}$CO \mbox{$J$=1--0}, and $^{13}$CO \mbox{$J$=1--0} integrated intensities, respectively.
Unlike the symmetric CS cone, these tracers are strongly asymmetric between the lobes.
SiO, a well-established shock tracer \citep{Schilke1997}, is brightest around the core and extends along the southern lobe in a narrower structure than the CS cone.
$^{13}$CO is bright mainly in the northern lobe, and C$^{18}$O is detected only there (contours in Figure~\ref{fig:cs_overview}(f)).
The $^{12}$CO emission is more extended than the CS cone.
However, unrelated gas along the line of sight blurs its outline, and the actual extent of the outflow in $^{12}$CO remains unclear.
The two lobes have similar integrated CS intensities, but SiO is about 3 times brighter in the south and $^{13}$CO is twice as bright in the north.
We show the three-color composite map of SiO, CS, and $^{13}$CO in Figure~\ref{fig:composite} to illustrate the overall structure of the outflow and the contrast between the two lobes.

\subsection{Internal Structure} \label{sec:internal}
\begin{figure*}[t]
\centering
\includegraphics{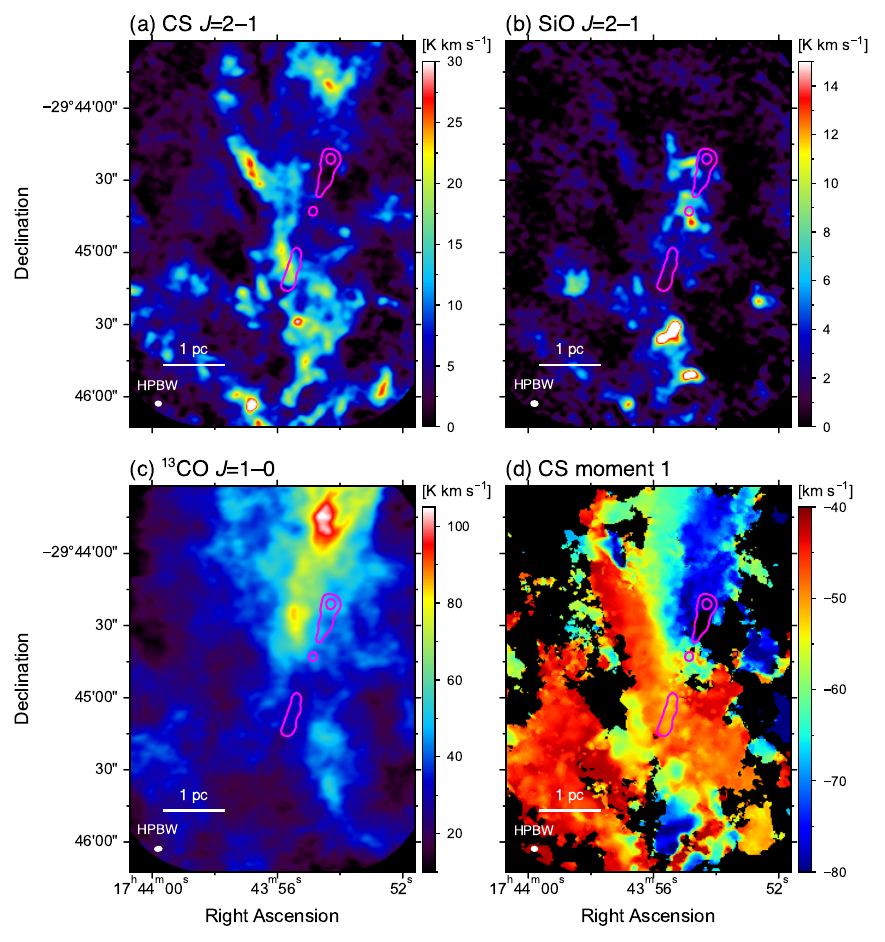}
\caption{(a)--(c) Integrated-intensity maps of the CS \mbox{$J$=2--1}, SiO \mbox{$J$=2--1}, and $^{13}$CO \mbox{$J$=1--0} lines, respectively, over $\vlsr=-90$ to $-40$ \kms, made from the feathered ALMA+Nobeyama cubes.
(d) Intensity-weighted mean velocity (moment 1) map of the CS line over the same velocity range, calculated using channels above $3\sigma$ and masked where fewer than three channels are used.
The magenta contours show the MeerKAT continuum at the levels of Figure~\ref{fig:cs_overview}.
The white filled ellipses in the lower-left corner of each panel indicate the HPBWs, and the scale bars correspond to 1 pc.
\label{fig:feather}}
\end{figure*}

Figure~\ref{fig:feather} shows the feathered ALMA+Nobeyama maps of the central part of the outflow at a resolution of $\sim3''$ (0.12 pc).
In the northern lobe, the CS map shows a bright curved ridge that outlines the eastern edge of the cone, resembling a cavity wall (Figure~\ref{fig:feather}(a)).
The southern lobe appears clumpier and has several compact peaks embedded in fainter extended emission.
Compared with CS and $^{13}$CO, the SiO emission is more fragmented and more closely aligned with the outflow axis (Figure~\ref{fig:feather}(b)).
Bright SiO peaks lie at the northern radio lobe, around the core, and in the southern clumps.
The eastern wall of the northern cone is also traced by weaker SiO emission.
The $^{13}$CO emission is distributed much more smoothly than CS and SiO (Figure~\ref{fig:feather}(c)).
The northern cone appears as a single broad structure, and the southern lobe lacks the clumpy structure seen in CS and SiO.

The CS velocity field resolves the kinematics around the radio jets (Figure~\ref{fig:feather}(d)).
The gas within the northern lobe contour is blueshifted to $\vlsr\simeq-80$ \kms, and that within the southern lobe contour is redshifted to $\vlsr\simeq-50$ \kms.
Their midpoint coincides with $\vsys\simeq-65$ \kms, and each is offset from it by $\delta v\simeq15$ \kms.
In the northern cone, a velocity gradient is clearly seen perpendicular to the outflow axis, with the velocity increasing from $\sim -75$ to $\sim -45$ \kms\ toward the eastern wall.
The southern lobe is mostly redshifted, but its velocity structure is complicated, showing no clear gradient perpendicular to the outflow axis.

\begin{figure*}[t]
\centering
\includegraphics{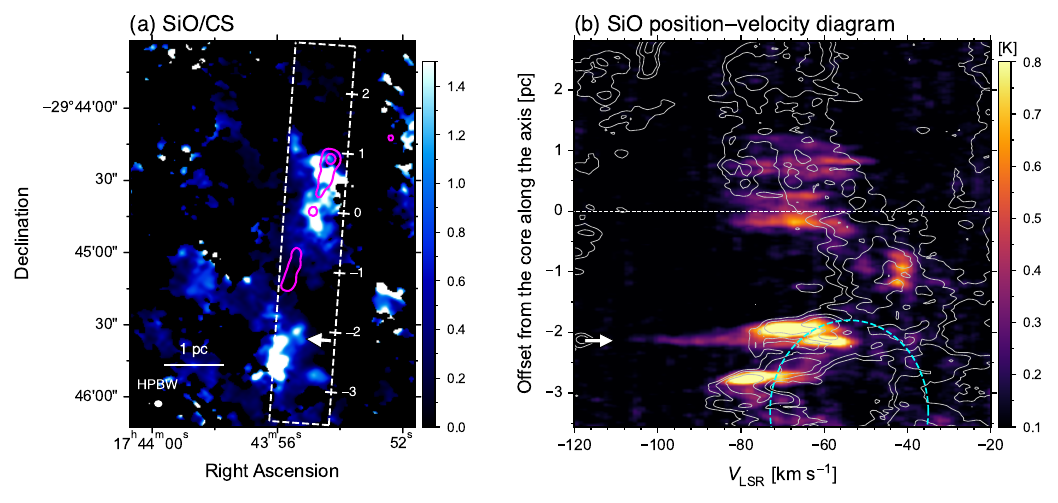}
\caption{(a) SiO/CS ratio map made from the integrated-intensity maps in Figures~\ref{fig:feather}(a) and (b), masked where the SiO integrated intensity is below $3\sigma$.
The CS map is smoothed to the SiO beam for the ratio map.
The dashed rectangle indicates the 1.0 pc wide slit along the outflow axis used for the position--velocity diagram in (b), with ticks at 1 pc intervals.
The magenta contours, white filled ellipse, and scale bar are the same as in Figure~\ref{fig:feather}.
(b) SiO position--velocity diagram along the slit.
The diagram shows the peak intensity across the slit width at each position and velocity after smoothing in velocity with a Gaussian of $\sigma=1$ \kms.
The gray contours show the CS diagram made in the same way at 0.36, 0.63, and 1.17 K.
The dashed horizontal line marks the position of the core.
The cyan dashed ellipse illustrates an expanding structure with a radius of $\sim1.5$ pc and an expansion velocity of $\sim20$ \kms.
The arrows in (a) and (b) mark the broad-line SiO clump located 2 pc south of the core.
\label{fig:shock}}
\end{figure*}

\subsection{Shocks and Expanding Motion} \label{sec:shock}
Figure~\ref{fig:shock}(a) shows the ratio of the SiO to CS integrated intensities in the feathered maps as a shock diagnostic.
The ratio exceeds unity along the jet axis near the core and in the southern clumps, far above the typical value of $\sim0.4$ in CMZ SiO clouds at these longitudes \citep{Takekawa2024,Takekawa2026}.
Such high ratios indicate strongly shocked gas along the jet axis (Section~\ref{sec:asym}).

Figure~\ref{fig:shock}(b) shows the SiO position--velocity diagram along the outflow axis overlaid with CS contours.
A clump located 2 pc south of the core (arrows in Figure~\ref{fig:shock}) has an exceptionally broad SiO line whose full velocity width reaches at least 50 \kms\ ($-105$ to $-55$ \kms).
The blueshifted wing beyond $-80$ \kms\ has no CS counterpart, and its emission comes from a compact region smaller than 0.2 pc.
This high-velocity SiO emission indicates a particularly strong shock at this position.

Beyond 2 pc south of the core, the CS emission splits into two velocity branches (Figure~\ref{fig:shock}(b)).
The redshifted branch at $\vlsr\gtrsim-45$ \kms\ is continuous with the redshifted emission of the southern lobe closer to the core, whereas the blueshifted branch departs from it and reaches $-80$ \kms\ at 3 pc.
The two branches are separated by up to $\sim40$ \kms.
The two branches are seen along the same lines of sight, and the blueshifted branch corresponds to the compact $-75$ \kms\ feature in the Nobeyama velocity field (Figure~\ref{fig:cs_overview}(c)).
SiO is especially bright on the blueshifted branch but faint on the redshifted one.
The two branches trace the near half of an ellipse (dashed ellipse in Figure~\ref{fig:shock}(b)).
Although the feathered field ends at 3.6 pc, the Nobeyama cube shows that the ellipse closes at 4--5 pc.
This velocity pattern suggests an expanding structure with a radius of $\sim1.5$ pc and an expansion velocity of $\sim20$ \kms, centered $\sim3.3$ pc from the core.

\section{Discussion} \label{sec:disc}
\subsection{Association with the Microquasar} \label{sec:assoc}
The apex of the two-sided cone coincides with the radio/X-ray core, the velocity reverses from blueshifted to redshifted across the core, and the cone extends along the radio jets.
Such a correspondence would not arise from a chance superposition of unrelated gas, and the velocity reversal about the core is not a property of an ordinary molecular cloud.
SiO is enhanced along the jet axis, an SiO clump on the outflow axis has a velocity width of at least 50 \kms, and the outer part of the southern lobe expands at $\sim20$ \kms\ (Figure~\ref{fig:shock}).
All of these features are naturally explained by the interaction between the relativistic jets and the ambient molecular gas.
The nonthermal radio blob lies just beyond the northern tip of the cone.
It may be a diffuse hot spot where the northern jet terminates outside the dense gas and accelerates particles, although it could be part of the nonthermal filament complex just to the north (see Figure~\ref{fig:cs_overview}(a)).

{The molecular cone has a projected full opening angle of $\sim30^\circ$, whereas the proposed 1.3 yr radio-jet precession has a half-opening angle of only $\sim2^\circ$ \citep{LuqueEscamilla2015}.
This precession alone cannot explain the opening angle of the cone.
However, a narrow jet can drive shocks laterally into the surrounding gas through the expansion of shocked material \citep[e.g.,][]{Asahina2017}.
The molecular cone can therefore be wider than the cone swept out by the radio-jet precession.}

The molecular association also constrains the location of the microquasar.
At $l=-0.88^\circ$, gas in circular rotation outside a Galactocentric radius of $\sim1$ kpc has $|\vlsr|\lesssim25$ \kms, so the outflow at $\vsys\simeq-65$ \kms\ is unlikely to be disk gas.
The only foreground feature within the velocity range of the outflow is the 3~kpc arm at $\vlsr\approx-55$ \kms\ \citep{DameThaddeus2008}.
The $^{12}$CO spectra toward the outflow have an absorption feature of the 3~kpc arm, so the outflow lies behind the arm.
The velocity dispersion of $\sigma_v\simeq10$ \kms\ on a scale of $\sim2$ pc is an order of magnitude above the size--line width relation of disk clouds \citep{Solomon1987} and is typical of the CMZ \citep{Oka2001}.
Both the outflow and the microquasar are therefore most likely in the CMZ.
The high X-ray absorbing column density toward the microquasar, $N_{\rm H}\simeq2\times10^{23}$ cm$^{-2}$ \citep{Natalucci2014}, and the heavy near-infrared extinction \citep{Marti2000} are also consistent with its location in the CMZ.

\subsection{North--South Asymmetry} \label{sec:asym}
The ambient molecular gas has different density structures in the two lobes.
At the $20''$ resolution of the Nobeyama maps, the two lobes have similar CS distributions and integrated intensities (Figure~\ref{fig:cs_overview}(b)).
The $^{13}$CO integrated intensity in the northern lobe is about twice that in the southern lobe, and C$^{18}$O is detected only in the north (Figure~\ref{fig:cs_overview}(f)).
The $^{13}$CO/$^{12}$CO integrated-intensity ratio in the northern lobe is also about twice that in the southern lobe.
The higher ratio and the C$^{18}$O detection are consistent with a higher molecular column density in the northern lobe, where $^{12}$CO is more optically thick.
A higher $^{13}$C abundance in the north could also raise the $^{13}$CO/$^{12}$CO ratio, but it would not explain the C$^{18}$O detection.
A difference in temperature could explain the $^{13}$CO contrast only if the temperature in the southern lobe were more than twice that in the northern lobe.
In the feathered maps at $\sim3''$ resolution, the northern CS emission forms a relatively continuous structure, whereas the southern lobe contains several compact peaks embedded in extended emission (Figure~\ref{fig:feather}(a)).
The molecular gas in the northern lobe therefore appears denser on average and more volume-filling, whereas the southern lobe contains dense clumps embedded in less dense gas.

These different density structures provide a natural explanation for the north--south asymmetry in SiO.
In the more continuous northern medium, the jet would transfer momentum to the ambient gas more efficiently, causing the shocks to decelerate rapidly.
The brighter and shorter northern radio lobe (Figure~\ref{fig:cs_overview}(a)) may also indicate that a larger fraction of the jet energy is dissipated closer to the core on that side.
Strong SiO emission in C-type shock models requires shock speeds of about 25 \kms\ or higher \citep{Schilke1997}.
The rapid shock deceleration in the north can therefore explain why SiO is faint beyond $\sim2$ pc in the northern lobe, although the molecular outflow extends farther north (Figures~\ref{fig:cs_overview}(d) and \ref{fig:composite}).
In the south, the jet would propagate farther through the less dense gas before striking dense clumps.
Such impacts can drive strong shocks into the clumps, as shown by magnetohydrodynamic simulations of a jet propagating through a clumpy medium \citep{Asahina2017}.
Since the SiO and CS \mbox{$J$=2--1} transitions have similar upper-state energies and critical densities, differences in excitation conditions alone are unlikely to account for the pronounced north--south contrast in SiO emission.
The contrast is therefore likely to reflect, at least in part, a difference in SiO abundance resulting from different shock conditions in the two lobes.

This contrast in gas structure may also explain why an expanding feature is detected only in the southern lobe.
In the north, the jet power would be distributed along the lobe rather than deposited at a single distant site.
In the south, more of the jet power could reach larger distances and be dissipated locally, producing the expanding feature centered $\sim2$ pc beyond the tip of the southern radio lobe.
The compact broad-line SiO component at $\sim2$ pc south of the core has a characteristic crossing time of $\lesssim10^{4}$ yr and may trace one of the most recent localized interactions in the outflow.
These molecular features may therefore preserve a record of the jet's propagation beyond the detected radio emission.

\subsection{Velocity Gradient and Jet History} \label{sec:gradient}

Across the northern cone, the velocity field shows a coherent gradient approximately perpendicular to the outflow axis, increasing from $\sim-75$ to $\sim-45$ \kms\ toward the east (Section~\ref{sec:internal}; Figure~\ref{fig:feather}(d)).
Similar transverse velocity gradients are observed in protostellar outflows and have been interpreted as rotation that carries angular momentum away from the disk \citep[e.g.,][]{Hirota2017}.
If the northern gradient traced the same process, however, the implied specific angular momentum would be $j\sim10\ {\rm pc\,km\,s^{-1}}$.
For comparison, the Keplerian specific angular momentum around a $5\,M_\odot$ black hole is $j_{\rm K}<0.15\ {\rm pc\,km\,s^{-1}}$ within 1 pc.
The value implied by the velocity gradient is too large to originate from gas gravitationally bound to the stellar-mass black hole, making this interpretation implausible.

A more plausible interpretation is a change in the jet direction.
Molecular gas encountered by the jet at different epochs would have been accelerated in slightly different directions, producing the observed smooth gradient.
The current northern radio jet lies near the western edge of the northern molecular cone, while the southern radio jet lies near the eastern edge of the southern cone (Figure~\ref{fig:cs_overview}(a)).
{This geometry is consistent with a long-term variation in the jet orientation.}
Even if the jet direction varied over time, a comparable velocity pattern would not necessarily appear in the southern lobe.
As discussed in Section~\ref{sec:asym}, the southern jet can propagate through less dense gas before interacting locally with dense clumps.
Such interactions may deflect the jet and produce a less ordered velocity field \citep{Asahina2017}.

\raggedbottom
\subsection{Molecular Energetics and Jet Power} \label{sec:energetics}
To examine the energy budget of the jet--outflow system, we estimate the kinetic energy of the molecular outflow and the jet power.
Assuming that the CS emission is optically thin and in local thermodynamic equilibrium (LTE) with $T_{\rm ex}=10$ K and $[\mathrm{CS}]/[\mathrm{H}_2]=10^{-8}$ \citep{Tsuboi2015}, we obtain a molecular gas mass of $M_{\rm out}\simeq1.2\times10^3\,\msun$ for the outflow.
The peak CS brightness temperature of the outflow in the Nobeyama map, 0.7 K, corresponds to an optical depth of $\tau\sim0.1$ for this $T_{\rm ex}$ if the emission fills the beam.
Even for an optical depth of $\tau\sim1$, the mass would increase only by a factor of $\tau/(1-e^{-\tau})\simeq1.6$.
The mass is close to its minimum at $T_{\rm ex}=10$ K and increases by less than 40\% for $T_{\rm ex}=5$--20 K and by a factor of 2.4 at 50 K.
The adopted CS abundance is typical of CMZ clouds, but estimates vary among the clouds by a factor of a few \citep{RequenaTorres2006}.
Since the mass is inversely proportional to the abundance, we regard it as uncertain by a similar factor.
The northern and southern lobes both have velocity dispersions of $\sigma_v\simeq10$ \kms, yielding a total kinetic energy of $E_k=(3/2)M_{\rm out}\sigma_v^2\simeq3.5\times10^{48}$ erg.
The derived physical properties of the outflow are summarized in Table~\ref{tab:props}.

\begin{deluxetable}{lccc}[t]
\tabletypesize{\footnotesize}
\tablewidth{0pt}
\tablecaption{Physical Parameters of the Molecular Outflow\label{tab:props}}
\tablehead{\colhead{Parameter} & \colhead{North} & \colhead{South} & \colhead{Total}}
\startdata
Projected length (pc) & 4.6 & 4.8 & 9.4 \\
Velocity dispersion, $\sigma_v$ (\kms) & 10.1 & 10.0 & 10.2 \\
Flow time, $t_{\rm flow}$ ($10^{5}$ yr) & 1.7 & 1.8 & \nodata \\
Mass, $M_{\rm out}$ ($10^{2}\,\msun$) & 6.1 & 5.4 & 11.5 \\
Kinetic energy, $E_k$ ($10^{48}$ erg) & 1.9 & 1.6 & 3.5 \\
Kinetic power, $E_k/t_{\rm flow}$ ($10^{35}$ erg s$^{-1}$) & 3.4 & 2.8 & 6.2 \\
\enddata
\tablecomments{The parameters are obtained from the CS \mbox{$J$=2--1} spectra summed within the cyan contour in Figure~\ref{fig:cs_overview}(a), divided into the two lobes at the core. Definitions of the derived parameters are given in Section~\ref{sec:energetics}.}
\end{deluxetable}

The northern and southern outflow lobes are blue- and redshifted, respectively, from $\vsys$ by approximately $\delta v=15$ \kms\ at the locations of the corresponding jet lobes.
If the entrained gas flows mainly along the outflow axis, its deprojected velocity is $v_{\rm flow}\simeq\delta v/\cos i$, where $i$ is the inclination of the axis from the line of sight.
X-ray spectral modeling suggests an accretion-disk inclination of approximately $55^\circ$--$65^\circ$ \citep{Stecchini2020,Bhuvana2023}.
Adopting $i=60^\circ$ for the outflow axis, we obtain a deprojected flow velocity of $v_{\rm flow}\simeq30$ \kms\ and a deprojected length of $L\simeq5.4$ pc for each lobe.
The characteristic flow timescale is $t_{\rm flow}=L/v_{\rm flow}\simeq1.8\times10^5$ yr.
Dividing $E_k$ by this timescale gives the time-averaged kinetic power of the molecular outflow, $E_k/t_{\rm flow}\simeq6.2\times10^{35}$ erg s$^{-1}$.

We estimate the time-averaged jet power by treating the molecular lobes as calorimeters and applying the self-similar lobe model of \citet{KaiserAlexander1997}, following its application to X-ray binaries by \citet{Tudose2006} and \citet{Tetarenko2018}.
We approximate each molecular lobe as a cone of deprojected length $L$ and base diameter $W$, with volume $V=\pi W^2L/12$.
We assume that $M_{\rm lobe}$ represents the ambient gas swept up from this volume and approximate the mean preshock density as $\rho_0=M_{\rm lobe}/V$.
We set the adiabatic indices of the jet, cocoon, and ambient medium to $\Gamma_j=\Gamma_c=\Gamma_x=5/3$.
The resulting power for each lobe is given by
\begin{equation}
Q_{\rm jet,lobe}=
\left[\frac{9}{16}+\frac{11}{32}\left(\frac{W}{L}\right)^2\right]
\frac{M_{\rm lobe}v_{\rm adv}^3}{L},
\label{eq:jet_power}
\end{equation}
where $v_{\rm adv}=dL/dt$ is the advance speed of the leading edge of the lobe into the ambient medium.
In the strongly compressed radiative limit, the swept-up gas moves nearly with the shock front, and we adopt $v_{\rm adv}\simeq v_{\rm flow}=30$ \kms\ as the fiducial value.
For an adiabatic strong shock, $v_{\rm adv}=(4/3)v_{\rm flow}\simeq40$ \kms, which we use as the upper value.
The expanding structure in the southern lobe provides an additional constraint on the advance speed.
Its center is redshifted by $\sim10$ \kms\ from $\vsys$, and its expansion velocity is $\sim20$ \kms\ (Figure~\ref{fig:shock}(b)).
If the velocity offset traces axial motion, deprojection for $i=60^\circ$ gives an axial speed of $\sim20$ \kms.
Adding the expansion velocity gives a leading-edge speed of $\sim40$ \kms.
Using $W=2$ pc and $L\simeq5.4$ pc, we sum the powers inferred for the northern and southern lobes to obtain
\begin{equation}
Q_{\rm jet}\simeq2.3\times10^{36}
\left(\frac{v_{\rm adv}}{30\,\mathrm{km\,s^{-1}}}\right)^3
\mathrm{erg\,s^{-1}}.
\label{eq:jet_power_total}
\end{equation}
The time-averaged jet power is therefore $Q_{\rm jet}\simeq(2.3$--$5.3)\times10^{36}$ erg s$^{-1}$ for the adopted range $v_{\rm adv}=30$--40 \kms.
These estimates assume that the outflow axis is perpendicular to the accretion disk.
However, the jet axis may deviate from the disk axis, as discussed for V404~Cyg and Cyg~X-1 \citep{MillerJones2019,Zdziarski2023,Prabu2026}.
For example, $Q_{\rm jet}$ would be 0.28 and 8.2 times the value for $i=60^\circ$ at $i=45^\circ$ and $75^\circ$, respectively, because $v_{\rm adv}\propto1/\cos i$ and $L\propto1/\sin i$ give $Q_{\rm jet}\propto\sin i/\cos^3 i$ approximately.

The present jet power can also be inferred from its empirical relation with the core radio luminosity at 8.6 GHz \citep{Kording2006,Kording2008}.
This relation applies to black hole binaries in the hard state and is calibrated with the jet power of Cyg~X-1 \citep{Gallo2005}.
Assuming a flat radio spectrum extending to 8.6 GHz, the MeerKAT 1.28~GHz core flux density of 0.4 mJy implies $Q_{\rm jet}\simeq3\times10^{36}$ erg s$^{-1}$, which is consistent with the calorimetric estimate.
The core is variable, but its 4.9 GHz flux densities of 0.2--0.5 mJy measured when it was detected \citep{Mirabel1992} give a similar jet power.
In the self-similar model, the lobe length grows as $L\propto t^{3/5}$, which gives a lobe age of $t=(3/5)L/v_{\rm adv}\simeq(0.8$--$1.1)\times10^5$ yr.
This age is comparable to the $\sim7\times10^4$ yr expansion timescale of the structure beyond the southern radio lobe, estimated from a radius of $\sim1.5$ pc and an expansion velocity of $\sim20$ \kms\ (Figure~\ref{fig:shock}(b)).
For $i=60^\circ$, the inferred jet power is 20\%--50\% of the present bolometric luminosity, $L_{\rm bol}\sim10^{37}$ erg s$^{-1}$, which is estimated from the unabsorbed 0.3--100 keV flux in the hard state \citep{Bhuvana2023}.
Accretion at the present level would therefore be sufficient to sustain the jet over the lifetime of the outflow.
The molecular kinetic power, $E_k/t_{\rm flow}$, is $\sim6\%$ of $L_{\rm bol}$, which is comparable to the $\sim5\%$ found for AGN-driven molecular outflows \citep{Cicone2014}.

\needspace{5\baselineskip}
\subsection{Implications} \label{sec:comp}
The two-sided cone is centered on the radio/X-ray core and aligned with the radio jets, its velocity reverses across the core, and strong shock signatures lie along the jets.
These features provide the first compelling evidence that a relativistic jet from a stellar-mass black hole drives a bipolar molecular outflow.
The north--south contrast suggests that the distribution of ambient gas controls where the jets dissipate their energy (Section~\ref{sec:asym}), and the velocity field of the northern cone may record a gradual change in the jet direction (Section~\ref{sec:gradient}).
The molecular lobes also yield a calorimetric estimate of the time-averaged jet power (Section~\ref{sec:energetics}).
\target\ is a parsec-scale analog of AGN such as IC~5063, where a radio jet propagating through a clumpy medium drives a molecular outflow \citep{Morganti2015}.
Several microquasars have been identified as PeVatrons \citep{HAWC2024,LHAASO2025}, and the dense molecular gas in the CMZ correlates with TeV $\gamma$-ray emission, suggesting hadronic interactions \citep{Aharonian2006}.
The dense gas of the outflow is therefore a potential target for cosmic-ray protons accelerated in this system, which motivates a TeV $\gamma$-ray search toward \target.
This jet--outflow system is a benchmark for how black hole jets transfer energy and momentum to molecular gas and alter its chemistry.

\needspace{6\baselineskip}
\section*{Acknowledgments}
We thank the anonymous referee for constructive comments that improved the manuscript.
We are grateful to the staff of the Nobeyama Radio Observatory (NRO) for their outstanding support during the 45~m telescope observations.
The 45~m radio telescope is operated by the NRO, a branch of the National Astronomical Observatory of Japan (NAOJ), National Institutes of Natural Sciences.
This Letter makes use of the following ALMA data: ADS/JAO.ALMA\#2017.1.00928.S and ADS/JAO.ALMA\#2019.1.01266.S.
ALMA is a partnership of ESO (representing its member states), NSF (USA), and NINS (Japan), together with NRC (Canada), NSTC and ASIAA (Taiwan), and KASI (Republic of Korea), in cooperation with the Republic of Chile.
The Joint ALMA Observatory is operated by ESO, AUI/NRAO, and NAOJ.
The MeerKAT telescope is operated by the South African Radio Astronomy Observatory, which is a facility of the National Research Foundation, an agency of the Department of Science, Technology and Innovation.
This study was supported by JSPS KAKENHI Grants-in-Aid for Early-Career Scientists, grant numbers JP19K14768 and JP24K17091.
Claude (Anthropic) and ChatGPT (OpenAI) assisted with English editing, reference checks, and improvements to the plotting scripts and takefits, our software for analyzing and visualizing FITS data cubes, which we used to make all maps and figures.
The authors verified all AI-assisted content and take full responsibility for the manuscript.

\facilities{No:45m, ALMA, MeerKAT}.
\software{CASA \citep{CASA2022}, astropy \citep{astropy2022}, NOSTAR \citep{Sawada2008}, takefits \citep{takefits}.}

\section*{ORCID iDs}
\noindent Shunya Takekawa\hfill\href{https://orcid.org/0000-0001-8147-6817}{0000-0001-8147-6817}\\
Tomoharu Oka\hfill\href{https://orcid.org/0000-0002-5566-0634}{0000-0002-5566-0634}

\end{document}